\documentclass[aps,prx,twocolumn,superscriptaddress,nofootinbib,floatfix]{revtex4-2}
\usepackage{amsmath,amssymb,bm,graphicx,xcolor,dsfont}
\usepackage[colorlinks=true,linkcolor=blue!60!black,citecolor=blue!60!black,urlcolor=blue!60!black]{hyperref}

\newcommand{\Coff}{C^{(4)}_{\mathrm{off}}}
\newcommand{\Cdiag}{C^{(4)}_{\mathrm{diag}}}
\newcommand{\SNR}{\mathrm{SNR}}

\begin{document}
\title{Classical simulation of quantum scrambling experiments}

\newcommand{\affYale}{\affiliation{Department of Applied Physics, Yale University, New Haven, Connecticut 06520, USA}}
\newcommand{\affYQI}{\affiliation{Yale Quantum Institute, Yale University, New Haven, Connecticut 06520, USA}}
\newcommand{\affUT}{\affiliation{Department of Computer Science, The University of Texas at Austin, Austin, Texas 78712, USA}}
\newcommand{\affNvidia}{\affiliation{NVIDIA, Santa Clara, California 95051, USA}}
\newcommand{\affFlatiron}{\affiliation{Center for Computational Quantum Physics, The Flatiron Institute, 162 5th Avenue, New York, New York 10010, USA}}

\author{Mateo C\'ardenes Wuttig}
\affYale
\affYQI
\author{Michelle Ding}
\affUT
\author{Scott Aaronson}
\affUT
\author{Jack Dunham}
\affFlatiron
\author{Antonio Mezzacapo}
\affNvidia
\author{Elica Kyoseva}
\affNvidia
\author{Hanfeng Gu}
\affNvidia
\author{Arpit Arora}
\affNvidia
\author{Taylor L. Patti}
\affNvidia
\author{Matthew Coudron}
\affNvidia
\author{Glen Evenbly}
\email{gevenbly@nvidia.com}
\affNvidia
\author{Joseph Tindall}
\email{jtindall@flatironinstitute.org}
\affFlatiron
\date{\today}

\begin{abstract}
We classically simulate recent out-of-time-order correlator (OTOC) experiments from Google, IBM and Algorithmiq, and BlueQubit, each reported to lie beyond the practical reach of known classical algorithms. Our approach, which we call the reduced quantum register (RQR) method, reduces the cost of simulating an $N$-qubit system to that of a smaller $N_q$-qubit register through pruning and classical approximations for the remaining qubits. For all three experiments, the estimated numerical errors of our simulations are comparable to or smaller than the experimental uncertainties. Our results clarify the boundary between classically simulable and genuinely hard OTOC regimes and provide an independent check of the experimental data.
\end{abstract}
\maketitle

\section{Introduction}
Quantum processors now routinely run circuits on more qubits than exact state-vector simulation can handle~\cite{arute2019,kim2023,morvan2024,robledo2025chemistry,king2025}. Approximate classical methods reach these system sizes by exploiting physically motivated structure, such as bounded entanglement in tensor networks~\cite{zhou2020,pan2022,tindall2024,tindall2025,rudolph2025,mauron2025}, the limited growth of Pauli strings in the Heisenberg picture~\cite{begusic2024,begusic2025spd,rudolph2025pp,angrisani2025,aharonov2023,schuster2024}, or learnable structure in the wavefunction captured by neural quantum states~\cite{carleo2017,jonsson2018,medvidovic2021, wiersema2026}. The underlying assumptions behind these methods fail, however, for the deep and strongly scrambling circuits now accessible on quantum processors~\cite{google2025echoes,ibm2026ole,bermejo2026, bluequbit2026}.

A typical observable measured in these scrambling circuits is the out-of-time-order correlator (OTOC)~\cite{larkin1969,shenker2014,maldacena2016,swingle2018,xu2024}. This correlator quantifies how a perturbation applied after a unitary circuit affects a subsequent measurement once the circuit has been reversed, a sequence known as an echo. In black-hole physics, OTOCs diagnose scrambling and the butterfly effect~\cite{shenker2014,maldacena2016}, while in many-body physics they describe the hydrodynamics of operator spreading~\cite{nahum2018,vonkeyserlingk2018} and distinguish chaotic from localized dynamics~\cite{fan2017}. They have been measured with nuclear spins~\cite{li2017}, trapped ions~\cite{garttner2017,landsman2019}, and superconducting qubits~\cite{mi2021,blok2021,braumuller2022}.

Three recent experiments using quantum computers have measured OTOCs in regimes that previous classical methods could not access. Google measured a second-order OTOC in random circuits of up to 65 qubits on its Willow processor and isolated the interference contribution by subtracting the Pauli-averaged signal~\cite{google2025echoes}. Meanwhile, IBM --- in collaboration with Algorithmiq --- measured an operator Loschmidt echo on 56 qubits of the \texttt{ibm\_boston} processor~\cite{ibm2026ole}. Here, the evolution is itself an imperfect echo, as it consists of $L$ layers of a circuit followed by the inverse of a slightly perturbed copy. Finally, and most recently, BlueQubit measured a second-order OTOC on 64 qubits of Quantinuum's Helios-1 trapped-ion processor~\cite{bluequbit2026}. 

Together, these experiments pose a common challenge for classical simulation: computing correlators dominated by interference between paths on more than 50 qubits across a range of interaction geometries. Since the most challenging instances of these experiments remain beyond the reach of exact simulation methods, the certification of their accuracy is an open question.

Here we simulate all three experiments by treating a fraction of the qubits in the circuit exactly as a \textit{reduced quantum register}, and sampling the remaining ones as classical variables, see Fig.~\ref{fig:1}. The accuracy of our approach is set by how much of the spreading operator lies outside the exactly simulated qubits. Our results show convergence while the fraction of qubits we treat exactly is still significantly less than one. Specifically, we achieve the following results:
\begin{itemize}
    \item On Google's 65-qubit second-order OTOC circuits~\cite{google2025echoes}, our predictions agree with the measured signals as well as an exact simulation would, given the processor's noise. The predicted signals of most circuits show clear convergence as the register grows. 
    \item For IBM and Algorithmiq's 56-qubit operator Loschmidt echo~\cite{ibm2026ole}, we expand the logarithm of the signal over clusters of the 35 kicked qubits and evaluate the resulting terms in the expansion with a reduced quantum register. The results converge in cluster and register size and agree with tensor-network values wherever these are converged in bond dimension. At larger depths, the signal decays as theoretically expected~\cite{gorin2006,duarte2026}: as $S_\infty+Ae^{- \gamma L}$ towards the value $S_\infty=\cos^{70}\delta$ of a fully scrambling circuit with kick angle $\delta$~\cite{ibm2026ole}. We reach circuit depths over twice as large as those realized experimentally on the quantum processor.
    \item For BlueQubit's charge-conserving circuits~\cite{bluequbit2026}, we extend exact simulations from an initial charge of $q=56$ down to $q=54$ and find close agreement with our simulations. At $q=50$, where BlueQubit claims a heuristic quantum advantage, our prediction lies within the combined $2\sigma$ experimental uncertainty.
\end{itemize}

Classical algorithms for OTOCs in random circuits have recently been developed for one-dimensional circuits~\cite{liu2026,lewis2026,mele2026}, and first-order OTOCs have been approximated by classical stochastic processes with coherent corrections from clusters of gates~\cite{suchsland2026}. Independent simulations of Google's experiment were reported concurrently with this work~\cite{bermejo2026ccs,bermejo2026dynamics}.

\section{Correlators and experiments}
We consider OTOCs that probe how a perturbation $B$, often called the \emph{butterfly operator}, spreads through an $N$-qubit system. Let $U(t)$ be the many-body unitary governing the evolution, so that $B(t)=U(t)^\dagger B\,U(t)$ in the Heisenberg picture. We probe $B(t)$ using a measurement operator $M$, which is a Pauli string acting on a subset of the qubits. For an initial pure state $|\psi_0\rangle$, the out-of-time-order correlator of order $k$ is defined as
\begin{equation}
C^{(2k)}=\langle\psi_0|\big[B^\dagger(t)\,M\,B(t)\,M\big]^{k}|\psi_0\rangle .
\label{eq:otoc}
\end{equation}
The first-order correlator $C^{(2)}$ measures how far the perturbation has spread onto the probe. At higher order, such as $C^{(4)}$, the Pauli paths of the spreading operator interfere.

Google's experiment on up to $N=65$ qubits of the Willow processor~\cite{google2025echoes} implements a circuit $U$ with up to $d=23$ cycles, each consisting of a layer of random single-qubit gates followed by a layer of iSWAP-like two-qubit gates (Methods). The perturbation $B$ is a Pauli $X$ operator on one or three qubits, and the probe is $M=Z_{q_m}$ on a single measured qubit $q_m$. Since the initial state $|\psi_0\rangle=|0\rangle^{\otimes N}$ is an eigenstate of $M$, $C^{(2)}$ can be measured by applying $U$, $B$ and $U^\dagger$ and reading out $q_m$, whereas $C^{(4)}$ repeats this echo with $M$ applied in between. To isolate the interference, the experiment also inserts random Pauli operators in the middle of each forward circuit and at the corresponding depth of the backward circuit. Averaging over these insertions gives a diagonal component $\Cdiag$. The measured signal is the off-diagonal contribution
\begin{equation}
\Coff =C^{(4)}-\Cdiag ,
\label{eq:coff}
\end{equation}
which vanishes without interference~\cite{google2025echoes}. 

In IBM and Algorithmiq's experiment on $N=56$ qubits of the \texttt{ibm\_boston} processor~\cite{ibm2026ole}, the circuit $U = U_\eta^\dagger U_0$ is itself an echo. Here, $U_0$ consists of $L$ layers of a kicked Ising circuit of single-qubit rotations and CZ gates, and $U_\eta$ is the same circuit with the rotation angles shifted by $\eta$ on a subset of qubits called ``scattering qubits'' (Methods). The perturbation is a kick $B=V_\delta=\prod_q e^{-{\rm i}\delta X_q}$ on a subset of the qubits, and the probe $M$ is a product of $Z$ operators on other qubits. Of the 11 scattering qubits, eight are among the kicked qubits and three are among the qubits on which $M$ acts.
The correlator is taken at infinite temperature, so $C^{(2)}$ of Eq.~\eqref{eq:otoc} is averaged uniformly over computational basis states. This gives the operator Loschmidt echo of Ref.~\cite{ibm2026ole}, 
\begin{equation}
S_\delta=2^{-N}\,\mathrm{Tr}\big[U M\,U^\dagger\,V_\delta^\dagger\,U M\,U^\dagger\,V_\delta\big].
\label{eq:ole}
\end{equation}

In BlueQubit's experiment on $N = 64$ qubits of Quantinuum's Helios-1 trapped-ion processor~\cite{bluequbit2026}, the circuit $U$ consists of $d = 14$ cycles of random $Z$ rotations and charge-conserving two-qubit gates on the edges of a random 5-regular graph. These gates preserve the total charge $Q = \sum_i (1 - Z_i)/2$, which counts the number of qubits in state $|1\rangle$. 
The perturbation $B=X_{q_b}$ flips the butterfly qubit $q_b$, changing the total charge by one. To probe the effect of this perturbation, a single-qubit Pauli measurement $M = Z_{q_m}$ is made on a qubit $q_m$ chosen at maximal (graph) distance from $q_b$. This measurement location also determines the initial state $|\psi_q\rangle$, where only the $q$ qubits farthest from $q_m$ are occupied. The signal is the full second-order OTOC:
\begin{equation}
C^{(4)}_q=\langle\psi_q|\big[B^\dagger(t)\,M\,B(t)\,M\big]^{2}|\psi_q\rangle.
\label{eq:c4q}
\end{equation}

Google's and IBM-Algorithmiq's circuits are two-dimensional, with two-qubit gates only between neighboring qubits on a square and a heavy-hex lattice, respectively, whereas BlueQubit's circuit couples qubits on a random graph that cannot be laid out in two dimensions with only local gates.

\section{The reduced quantum register method} 
\label{sect:iii}

%%%%%%%%%%%%%%%%%%%%%%%%%%%%%%
% Figure 1
\begin{figure}[t]
\centering
\includegraphics[width=\columnwidth]{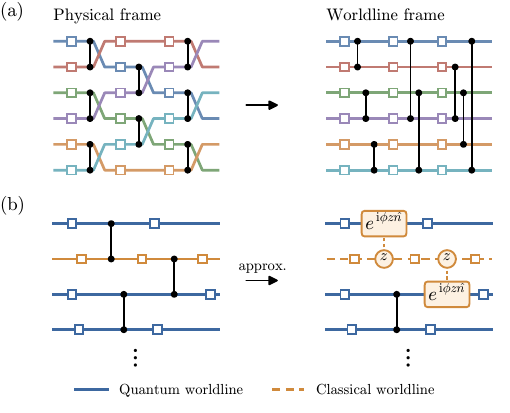}
\caption{\textbf{Reduced quantum register method for simulating scrambling circuits.} (a)~Quantum circuit in the physical frame and the same circuit in the worldline frame. Wire crossings in the physical frame represent SWAP gates, black dots represent two-qubit gates diagonal in the computational basis, and hollow boxes represent single-qubit gates. (b)~The reduced quantum register (RQR) method simulates $N_q$ of the worldlines exactly as a quantum register (blue) and treats the remaining $N-N_q$ as a classical register of bits (orange), whose trajectories are sampled over and interact with the quantum register through conditional phase gates.}
\label{fig:1}
\end{figure}
%%%%%%%%%%%%%%%%%%%%%%%%%%%%%%

The reduced quantum register (RQR) method uses a state vector to exactly simulate a \emph{quantum register} of the $N_q$ qubits that carry most of the support of the spreading operator $B(t)$. The qubits outside this register are replaced by sampled classical variables, as is common in simulations of nuclear spins and spin baths~\cite{starkov2018,witzel2014}. Thus, the cost of each sample scales as $2^{N_q}$ rather than $2^N$. Exact schemes that cut a circuit into smaller parts, such as hybrid Schr\"odinger--Feynman simulation~\cite{markov2018,burgholzer2021} or schemes that trade qubits for classical processing~\cite{bravyi2016,peng2020}, pay an additional factor exponential in the number of gates or wires cut. RQR avoids this factor by treating the qubits outside the register classically. Its accuracy is instead set by the part of $B(t)$ left outside the register.

\paragraph*{Worldlines.}
Every two-qubit gate in Google's and IBM-Algorithmiq's circuits is diagonal in the computational basis, up to a SWAP. Specifically, Google's gates are a SWAP followed by a diagonal gate~\cite{google2025echoes}, whereas IBM-Algorithmiq's are CZ gates. Relabeling the two qubits at every SWAP lets each qubit follow a \emph{worldline} through the circuit (Fig.~\ref{fig:1}a). In this exact frame, worldlines interact only through diagonal phases~\cite{boixo2017}. The quantum register holds $N_q$ of these worldlines, and the rest are classical bits that act on it only through phases (Fig.~\ref{fig:1}b). In the IBM-Algorithmiq circuits, which do not have SWAP gates, worldlines coincide with the physical qubits.

\paragraph*{Classical sampling.}
For Google's and the IBM-Algorithmiq circuits, each worldline $j$ outside of the quantum register is replaced by a classical bit $z_j$ that starts at the input value of its qubit and flips at each single-qubit gate with the probability that the gate flips a basis state. When this random binary signal meets a register worldline $a$ at a gate $e^{i(\alpha_a n_a+\alpha_j n_j+\phi_{aj}n_an_j)}$, with $n_a=(1-Z_a)/2$, the gate becomes the conditional phase $e^{i(\alpha_a+\phi_{aj}z_j)n_a}$ acting on that worldline. Because each bit follows the same history in every copy of $U$ and $U^\dagger$, these phases cancel wherever the perturbation has not spread.

The following details of our simulations are specific to the experiment considered:
\begin{itemize}
\item \textbf{Google's second-order OTOC.} The register holds the worldlines of $B$ and $M$ and those on which an incoherent random walk over Pauli strings (Methods), computed before the simulation, places the most weight. 
\item \textbf{IBM and Algorithmiq's operator Loschmidt echo.} The kick in IBM and Algorithmiq's experiment acts on 35 qubits at once. To address this, we first expand $\log S_\delta$ over increasingly-sized clusters of kicked qubits, truncate this series, and then treat each term that we keep with our RQR approach. For each term, the register consists of the $N_q$ wires closest to the kicked qubits of that cluster and to the paths connecting them, ranked by graph distance (Methods).
\item \textbf{BlueQubit's charge-conserving circuits.} The two-qubit gates can coherently mix $|01\rangle$ and $|10\rangle$, so no worldline frame reduces all interactions to phases. We instead minimize hopping between worldlines by exchanging qubit labels whenever a charge is more likely to hop than to stay in place. We treat the remaining hopping exactly within the register. At its boundary we retain only the phase shifts induced by sampled bits held fixed along their worldlines. To estimate the effect of the neglected hopping, we restore each omitted worldline to the $N_q$-qubit register in turn and compute the shift in the OTOC. We also include weighted corrections for the non-additive contributions of pairs of omitted worldlines and exploit $U(1)$ symmetry to evolve only the charge sectors reached by the echo.
\end{itemize}

\section{Results}
\subsection{Google's second-order OTOC}

%%%%%%%%%%%%%%%%%%%%%%%%%%%%%%
% Figure 2
\begin{figure}[htb!]
\centering
\includegraphics[width=\columnwidth]{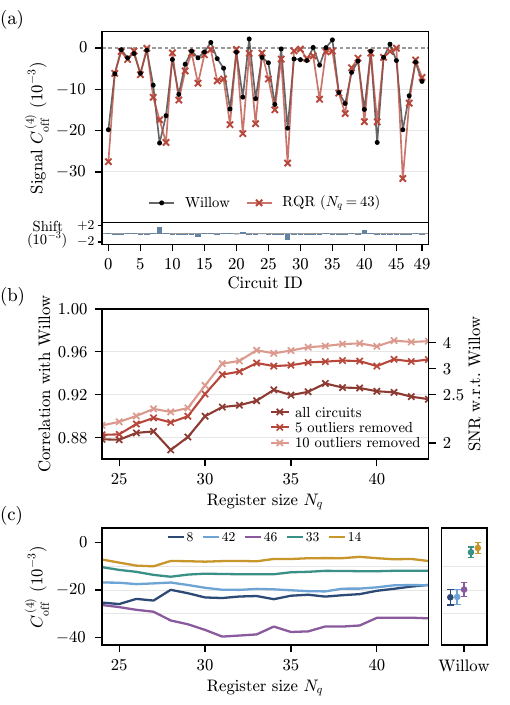}
\caption{\textbf{Google's 65-qubit OTOC$^{(2)}$.} (a)~Signal $C^{(4)}_{\mathrm{off}}$ of each of the 50 circuits measured on Willow~\cite{google2025echoes} (black circles) and predicted by RQR with $N_q=43$ (red crosses). Below: the change in the prediction from $N_q=41$ to $N_q=43$, on the same vertical scale. (b)~Correlation of the predictions with the measured values (left axis) and the corresponding SNR w.r.t.\ Willow (right axis) as a function of the register size $N_q$, for all circuits and with the 5 or 10 circuits of largest deviation between RQR at $N_q=43$ and the processor removed. (c)~$C^{(4)}_{\mathrm{off}}$ against $N_q$ for the five circuits with largest deviation from Willow at $N_q = 43$, labeled by circuit ID. Right: the values measured on Willow, using one standard deviation of the empirical error model of Ref.~\cite{google2025echoes} for the error bars. Signals are all in multiples of $10^{-3}$.}
\label{fig:google}
\end{figure}
%%%%%%%%%%%%%%%%%%%%%%%%%%%%%%

We use the RQR method to predict $\Coff$ for all 50 circuits of Google's 65-qubit experiment over register sizes up to $N_q=43$, averaging over at least four classical sampling rounds for each circuit and register size. Figure~\ref{fig:google}a shows close agreement between the simulated $\Coff$ values at $N_q=43$ and the Willow measurements of Ref.~\cite{google2025echoes}. The largest deviations occur for circuits with large signals, whose measured magnitudes are mostly smaller than we predict. Most simulated signals are already well converged at $N_q=43$, shifting by less than the marker size between $N_q=41$ and $N_q=43$ (Fig.~\ref{fig:google}a, bottom).

Figure~\ref{fig:google}b compares our predictions with the experimental measurements through the Pearson correlation $\rho$ and the signal-to-noise ratio $\SNR=[2(1-\rho)]^{-1/2}$. Growing the register size $N_q$ systematically improves the simulation accuracy and initially raises the correlation with experiment, reaching $\rho\approx 0.925$ ($\SNR\approx 2.6$) at $N_q=34$, beyond which it levels off. This saturation is consistent with the experimental noise level: the processor's projected SNR of 2--3 implies that even an exact simulation would correlate with the measured values only at $\rho\approx 0.88$--$0.94$. The plateau beyond $N_q\approx 34$ indicates that experimental noise begins to dominate over register-truncation error, suggesting that our largest-$N_q$ registers predict $\Coff$ more accurately than the hardware measurements.

Figure~\ref{fig:google}c tracks $\Coff$ against $N_q$ for the five circuits with the largest discrepancy between our $N_q=43$ predictions and Willow, where the two differ by up to three published experimental error bars (removing these five outliers raises the ensemble correlation in Fig.~\ref{fig:google}b to $\rho\approx 0.95$). In four of these five cases, the simulated signal has largely plateaued well before $N_q=43$, indicating that experimental error could be the source of the discrepancy. In the remaining case, circuit 8, the RQR prediction still shifts by roughly 20\% between $N_q=39$ and $43$, but trends away from the measured value as $N_q$ increases, so it would match experiment only if that trend reversed at larger register sizes. Convergence curves for all 50 circuits are shown in Appendix~\ref{sec:apxd-signals}. They indicate that most signals, although not all, are well converged by $N_q=43$.

A reduced quantum register of $N_q=30$ worldlines, the smallest whose correlation reaches the range expected for an exact simulation, requires only a few seconds per circuit on four GPUs, compared with roughly two hours per circuit on the Willow processor~\cite{google2025echoes}.

We further examine the convergence of the RQR method on circuits of up to 40 qubits and compare the signals with exact and experimental values in Appendix~\ref{sec:benchmark}. On the 27- and 40-qubit circuits, the RQR signal-to-noise ratio exceeds that of Willow with 20 and 27 worldlines, respectively.

In general, the register size required for a given accuracy is set by the geometry of the circuit, namely the gate layout, the depth, and the positions and number of the measurement and butterfly qubits, which together determine the corridor of worldlines that carries the echo signal. We analyze this in Appendix~\ref{sec:geom-landscapes}, where we map this corridor for variants of the 65-qubit circuit and for Google's 95-qubit first-order OTOC circuits. The fraction $N_q/N$ of qubits that must be kept in the register to reach a given accuracy does not necessarily carry over from the smaller circuits of Ref.~\cite{google2025echoes} to the larger ones.
Additionally, in Appendix~\ref{sec:otoc1-method} we simulate first-order correlators and compare them with Google's measurements on circuits of up to 95 qubits.

\subsection{IBM and Algorithmiq's operator Loschmidt echo}
%%%%%%%%%%%%%%%%%%%%%%%%%%%%%%
% Figure 3
\begin{figure}[t]
\centering
\includegraphics[width=\columnwidth]{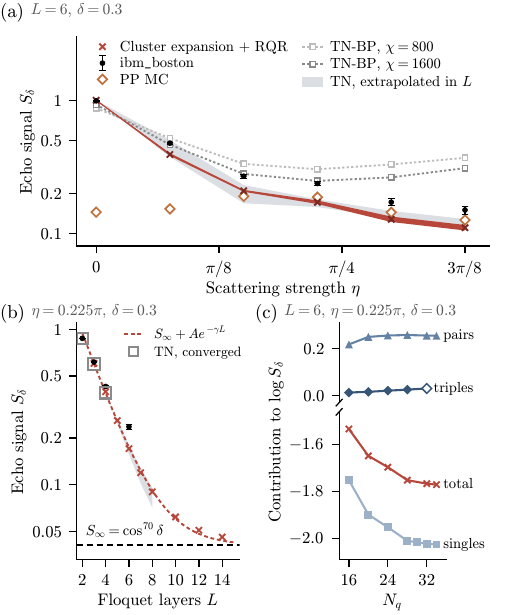}
\caption{\textbf{IBM and Algorithmiq's operator Loschmidt echo on 56 qubits.}
(a)~Echo signal $S_\delta$ at $L=6$ Floquet layers and kick angle $\delta=0.3$ as a function of the scattering strength $\eta$. Red, cluster expansion through pairs of kicked qubits, each term computed with RQR, with registers of $N_q=34$ for single kicked qubits and $N_q=28$ for pairs. The thickness of the line represents the size of the three-qubit terms and thus estimates the numerical uncertainty. Black, globally rescaled \texttt{ibm\_boston} data of Ref.~\cite{ibm2026ole} with shot-noise error bars. Orange diamonds, Pauli-propagation Monte Carlo of Ref.~\cite{ibm2026ole}. Dotted gray, tensor-network belief propagation in the Heisenberg picture, which are not converged in the \hbox{bond dimension $\chi$}. Gray band, tensor-network values extrapolated in depth from the bond-dimension-converged values at $L\le4$. 
(b)~$S_\delta$ as a function of $L$ at $\eta=0.225\pi$. Squares show tensor-network values converged in bond dimension. For deep circuits the echo approaches $S_\infty=\cos^{70}\delta\approx0.041$ (dashed), its analytical value for $L \rightarrow \infty$~\cite{ibm2026ole}. Our results follow $S_\infty+Ae^{-\gamma L}$ (dotted), with $A=2.36$ and $\gamma=0.48$ fitted to $3\le L\le14$.
(c)~Contributions of single kicked qubits and pairs of kicked qubits, at $L=6$ as a function of $N_q$. The sum of these contributions gives the estimated `total' $\log S_\delta$. The contribution from triples, the next expansion order, is also shown. The open symbol represents an average over a subset of the $\varphi^{(ijk)}$ terms.}
\label{fig:IBM}
\end{figure}
%%%%%%%%%%%%%%%%%%%%%%%%%%%%%%

IBM and Algorithmiq's operator Loschmidt echo circuits involve structured gates instead of random ones, with regions of fast and slow operator spreading~\cite{ibm2026ole}. The echo is taken at infinite temperature, see Eq.~\eqref{eq:ole}, so every qubit is initialized in a random bit and the result is averaged over many initial states. The kick acts on a set $Q$ of 35 of the 56 qubits at once, i.e. $B=V_\delta=\prod_{q \in Q} e^{-{\rm i}\delta X_q}$. We therefore expand $\log S_\delta$ over clusters of these kicked qubits~\cite{yang2008},
\begin{equation}
\log S_\delta=\sum_i\varphi^{(i)}+\sum_{i<j}\varphi^{(ij)}+\sum_{i<j<k}\varphi^{(ijk)}+\dots,
\label{eq:expansion}
\end{equation}
where $\varphi^{(i)}=\log S^{(i)}_\delta$ is the logarithm of the echo with only qubit $i$ kicked, $\varphi^{(ij)}=\log S^{(ij)}_\delta-\varphi^{(i)}-\varphi^{(j)}$ is the change when $i$ and $j$ are kicked together, and so on.

For the small kick angle used, $\delta=0.3$, this expansion converges rapidly in cluster size: each sum in Eq.~\eqref{eq:expansion} is about an order of magnitude smaller than the one before (Fig.~\ref{fig:IBM}c). To second order in $\delta$, $\log S_\delta$ thus contains only single-qubit and pair terms, and clusters of three or more kicked qubits enter only at higher order. For the results we present, we therefore truncate after the pairs and evaluate every $\varphi^{(i)}$ and $\varphi^{(ij)}$ with the reduced quantum register method. We find each term converges once the register holds roughly half of the qubits in the circuit (Fig.~\ref{fig:IBM}c). The three-qubit terms in Eq.~\eqref{eq:expansion} change $S_\delta$ by about 1\% at $L\le4$ and 3\% at $L=6$ and thus give an estimate of the numerical error.  

Where the tensor network is converged in bond dimension, at $L\le4$, the two independent classical methods agree to within $0.01$ (Fig.~\ref{fig:IBM}b). At greater depth, the tensor-network values can only be extrapolated in $L$, assuming an exponential decay to a finite floor~\cite{gorin2006,duarte2026}, because the bond dimensions required are computationally prohibitive. At $\eta=0.225\pi$, our results lie inside the resulting band at every depth (Fig.~\ref{fig:IBM}b). At $L=6$, they lie inside it for every scattering strength up to $\eta=0.225\pi$. The RQR method also extends efficiently to depths of $L=14$, well beyond those realized with the quantum processor. There, the echo decays towards $S_\infty=\cos^{70}\delta$, the value expected for a fully scrambling circuit, and follows the functional form $S_\delta=S_\infty+Ae^{-\gamma L}$ that theoretical work on OTOCs predicts at large $L$~\cite{gorin2006,duarte2026}.

Interestingly, our predictions systematically fall below the globally rescaled experimental measurements for all nonzero scattering strengths investigated at \(L=6\) (Fig.~\ref{fig:IBM}a). The discrepancy is considerably larger than both the statistical uncertainty in the experimental measurement and the estimated contributions of the larger qubit clusters to our prediction.

The cost of our method is set by the register sizes and the cluster size at which the expansion is truncated. The $\varphi$-terms that make up the expansion can all be computed independently of one another. With registers of 34 wires for the single-qubit terms and 28 wires for the pairs, computing $S_\delta$ (at $L=6$ and for a fixed $\eta$) required under two hours of wall time on 1{,}440 CPU cores (30 nodes with 48 cores each). Reducing the registers down to $N_q = 30$ and $N_q = 24$ wires changes $S_\delta$ by 0.7\% and reduces the cost sixteen-fold\footnote{The use of GPUs for these calculations in a future version will speed these timings up significantly.}. For comparison, each tensor-network value at $L=6$ and bond dimension $\chi=1600$ takes just under 2.5~hours of total wall time using 12 H200 GPUs. The quantum processor, meanwhile, takes about 45~minutes per kick angle at $L=6$, or about 1.5~hours including the $\delta=0$ reference used for rescaling~\cite{ibm2026ole}.

\subsection{BlueQubit's charge-dependent scrambling}

%%%%%%%%%%%%%%%%%%%%%%%%%%%%%%
% Figure 4
\begin{figure}[!t]
\centering
\includegraphics[width=\columnwidth]{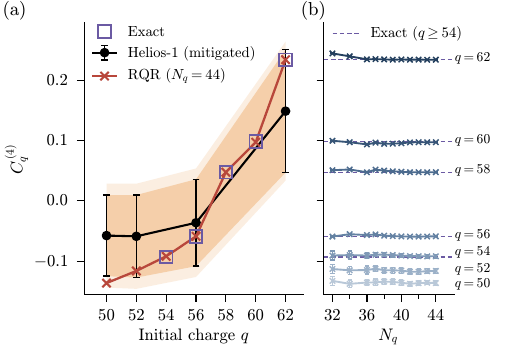}
\caption{\textbf{BlueQubit's charge-dependent scrambling on 64 qubits.} (a)~RQR predictions using a register of $N_q=44$ qubits compared with exact simulations and error-mitigated measurements on Helios-1~\cite{bluequbit2026}, at the initial charges $q$ of Ref.~\cite{bluequbit2026}, including the instance of reported quantum advantage at $q=50$. The inner and outer orange bands denote statistical and combined experimental uncertainties, respectively ($2\sigma$), with the latter including contributions from calibration uncertainty and additional hardware scatter. (b)~Dependence of the predicted signal on register size $N_q$ for seven initial charges $q$. Error bars denote twice the sampling standard error. Dotted lines denote exact values, obtained for $q \geq 54$.}
\label{fig:bq}
\end{figure}
%%%%%%%%%%%%%%%%%%%%%%%%%%%%%%

BlueQubit's experiment provides a particularly direct test of our approach, as the difficulty of classical simulation can be varied without changing the underlying quantum circuit. Their circuit acts on 64 qubits arranged on a random 5-regular graph. Each cycle applies random single-qubit $Z$ rotations followed by random charge-conserving two-qubit gates on one of five edge-matchings of the graph~\cite{bluequbit2026}. Close to full filling, the dynamics can be described in terms of the motion of a small number of vacancies. Reducing the initial charge from $q=56$ to $q=50$ introduces just six additional vacancies, yet increases the dimension of the largest charge sector visited by the echo by a factor of approximately 3,200~\cite{bluequbit2026}.

We first extend the exact simulations of Ref.~\cite{bluequbit2026} from $q=56$ down to $q=54$, allowing us to benchmark our approach closer to the regime of reported quantum advantage. We perform RQR simulations for seven initial charges, $q=50,52,\ldots,62$, using quantum registers ranging in size from $N_q=32$ to $N_q=44$. Our results reproduce the strong charge dependence of $C^{(4)}_q$, including its change of sign between $q=56$ and $q=58$ (Fig.~\ref{fig:bq}a). At $N_q=44$, the largest absolute discrepancy across the five charges for which we have exact results is $1.2\times10^{-3}$, considerably smaller than the experimental uncertainties.

At $q=50$, the instance for which Ref.~\cite{bluequbit2026} claims a heuristic quantum advantage, we obtain a signal of $C^{(4)}_{50}=-0.1363$ with a 44-qubit register. This prediction lies within the combined $2\sigma$ uncertainty of the error-mitigated experimental measurement of $-0.058\pm0.043$ ($1\sigma$), although outside the interval due to shot noise alone. Indeed, our predictions lie within the combined $2\sigma$ experimental uncertainties at all four measured charges shown in Fig.~\ref{fig:bq}a, for every register size investigated (Fig.~\ref{fig:bq}b).

The Monte Carlo standard error at $q=50$ and $N_q=44$ is $0.0018$ from 32 samples. At $q=50$, we cannot directly quantify the remaining bias due to the finite register size. Nevertheless, we find that increasing $N_q$ from 40 to 44 changes the predicted signal by less than $0.002$ at every charge studied (Fig.~\ref{fig:bq}b).

Computing our $q=50$ prediction with a $44$-qubit register required approximately 410 GPU-hours on NVIDIA B200 GPUs. However, reducing the register to 32 qubits yields a prediction within $3\%$ of this value in less than two GPU-hours, compared to 52 minutes on Quantinuum's Helios-1 trapped-ion processor~\cite{bluequbit2026}.

\section{Outlook}
We have used the reduced quantum register (RQR) method, which treats a fraction of the qubits exactly as a quantum register and replaces the rest with stochastic classical bits, to classically simulate three recent quantum scrambling experiments from Google, IBM and Algorithmiq, and BlueQubit~\cite{google2025echoes,ibm2026ole,bluequbit2026}. Each of these experiments was claimed to lie beyond the practical reach of classical algorithms.

Although exact values are out of reach for most of the circuits considered, the convergence of our simulations with register size gives numerical uncertainties comparable to or smaller than those of the experiments. The fact that the simulations we perform and the measurements taken on the devices agree to within uncertainties on many of the data points corroborates the accuracy of the processors in a regime where, prior to this work, it could not be assessed. Where the two differ, our simulations provide a reference against which error-mitigation schemes and future devices can be tested.

Looking forward, our results suggest how to design scrambling experiments that may remain beyond classical reach. Our simulations succeed because the spreading operator in each experiment is concentrated on a few dozen worldlines, whatever the total number of qubits. Experiments that aim to move beyond the reach of an RQR-based method should therefore spread the operator over many more worldlines than the largest simulable register. This can be done, for instance, through deeper circuits, more butterfly qubits, or larger separations between the butterfly and measured qubits. In Appendix~\ref{sec:geom-landscapes}, we explore some of these considerations. Additional butterfly qubits, for example, are expected to add worldlines to the required register. All of these changes naturally shrink the signal relative to the device noise, so such experiments will become increasingly feasible as error rates fall.

More broadly, the RQR approach applies to circuits with a wide range of two-qubit gates, from the iSWAP-like and CZ gates of superconducting processors to the charge-conserving gates of trapped-ion experiments. Moreover, the reduced register can be simulated with a wide range of classical methods, from state vectors distributed over many GPUs to tensor networks or neural quantum states. We therefore expect RQR to serve as a classical cross-check for other echo and scrambling experiments~\cite{mi2021}, and for the use of these correlators in learning Hamiltonians and molecular structure~\cite{schuster2023,anand2026,obrien2022,zhang2025}.

\section*{Methods}
\subsection*{Register selection}
To select a reduced register of $N_q$ qubits from an $N$-qubit circuit, we rank the worldlines by their estimated influence on the echo and retain the first $N_q$. The resulting registers are nested and always include the worldlines of $M$ and $B$.
 
The importance of a worldline is largely determined by the geometry of the circuit, particularly its position relative to $M$ and $B$. However, even for circuits with identical geometry, the relative importance of individual worldlines also depends to some degree on the specific gates applied. Adapting the register to each circuit can therefore substantially improve the accuracy of our simulations at fixed register size (Appendix~\ref{sec:geom-register}). The procedure for estimating the influence of each worldline differs between the three experiments, as detailed below.

\paragraph*{Google.} We rank the worldlines of each circuit with a random walk of Pauli strings that mimics operator spreading in random circuits~\cite{nahum2018,vonkeyserlingk2018}. The walk follows a single Pauli string backward through $U$, starting from $B$. At each single- or two-qubit gate $G$, the walker replaces the current string $P$ by $P'$ with probability
\begin{equation}
p(P\to P')=\big[2^{-N}\,\mathrm{Tr}\big(P'\,G^\dagger P\,G\big)\big]^2 .
\label{eq:walk}
\end{equation}
A single-qubit gate only changes the Pauli on its worldline, turning $X$, $Y$ or $Z$ into one of the three, while the identity stays unchanged. Google's two-qubit gates are diagonal in the worldline frame, so they commute with $I$ and $Z$ on both of their worldlines and leave the string unchanged if neither carries $X$ or $Y$. If exactly one of them carries $X$ or $Y$, the gate adds a $Z$ to the other worldline, or removes one already there, with probability $\sin^2(\phi_{jk}/2)$, where $\phi_{jk}$ is its coupling phase. A later single-qubit gate can turn this $Z$ into $X$ or $Y$, which spreads the operator to that worldline. A walk contributes to the echo if its final string anticommutes with $M$. This estimate ignores interference between Pauli paths, but it shows where the operator spreads.

We then select the register by greedy backward elimination. In each walk, a worldline outside the register skips all single-qubit gates. Starting from all worldlines, we repeatedly remove the worldline whose removal changes the outcome of the fewest walks, comparing walks with the same random numbers ($6.4\times10^4$ per circuit), as long as every qubit of $B$ keeps a path to $M$ through the remaining register. Reversing the order of removal gives the ranking. This approach takes a few seconds for each circuit.

\paragraph*{IBM and Algorithmiq.} Each term of the cluster expansion, Eq.~\eqref{eq:expansion}, gets its own register, with the kicked qubits of that term playing the role of $B$. Since the two-qubit gates are CZ gates ($\phi_{jk}=\pi$), the kicked operator spreads along the edges of the heavy-hex graph, so we order the worldlines geometrically. For a single kicked qubit $i$, worldline $w$ is ranked by its distance $d(i,w)+d(w,M)$ on the graph, so the worldlines on the shortest paths from $i$ to $M$ enter the register first. For a cluster of two or three kicked qubits, we merge the single-qubit orders of its kicked qubits. When the kicked qubits are far apart (graph distance above 6), we take worldlines alternately from this merged order and from the shortest tree joining the kicked qubits to $M$.

\paragraph*{BlueQubit.} We use the same ordering of worldlines for all seven initial charge $q$ settings. We select the first 24 worldlines, after exchanging qubit labels as described in Sec.~\ref{sect:iii}, based on their hopping probabilities and their influence on the OTOC in preliminary simulations at $q=58$ and $60$. We then grow the register one worldline at a time, favoring those that contribute most to the pair corrections. Beyond $N_q=40$ worldlines, we also favor worldlines whose inclusion reduces the sampling variance.

\section*{Note on related recent work}
In the final stages of preparing this manuscript, we became aware of independent work by Bermejo and Cerezo~\cite{bermejo2026ccs,bermejo2026dynamics}, who simulate Google's OTOC experiments~\cite{google2025echoes} with a related approach.

\section*{Data availability}
Google's random OTOC circuits and the exact and processor-measured values are available from Ref.~\cite{google2025zenodo}. The circuits for the operator Loschmidt echo are defined in Ref.~\cite{ibm2026ole}, and BlueQubit's charge-conserving OTOC circuits are defined in Ref.~\cite{bluequbit2026}.

\section*{Contributions}
M.C.W., G.E. and J.T. were responsible for algorithm development and numerical simulations. T.L.P., A.A., M.D. and M.C. contributed mathematical analysis on circuit hardness/simplification. 
J.D. provided the tensor network results using the \texttt{TensorNetworkQuantumSimulator.jl} package \cite{tindall2023gauging,rudolph2025} and distributed the tensor network itself over twelve H200 GPUs. 
Other authors contributed ideas, theory, and suggestions useful to the design of the algorithms and/or analysis of the results. 

\section*{Acknowledgments}
The work of M.C.W. at Yale University was supported by NSF Grant No. DMR-2410182.
M.C.W. acknowledges the hospitality of the Center for Computational Quantum Physics at the Flatiron Institute, a division of the Simons Foundation. M.D. acknowledges support from the U.S. Department of Energy, Office of Science, Office of Advanced Scientific Computing Research (ASCR), through the Accelerated Research in Quantum Computing (ARQC) program under the AQuA-DATA project (Advanced Quantum Algorithms for Diverse Applications and Theoretical Advancements in Science), under Contract No. DE-AC02-06CH11357.

\paragraph*{AI assistance and algorithm development}
Frontier LLMs assisted in the development of this work and preparation of the manuscript. M.C.W. prompted Google's Antigravity Gemini 4 Carbon to develop a method similar to quantum embedding methods for simulating OTOCs. G.E. independently used an agentic workflow with Anthropic's Claude Fable 5.2 to develop, implement and test a similar method based on an exploration in the space of cluster methods. The methods were iterated with further frontier LLMs (OpenAI's Codex Astra 6.2 and Anthropic's Claude Fable 5.2) and combined together by the authors.
The authors are responsible for the content of the manuscript and its results.

\bibliographystyle{apsrev4-2-etal}
\bibliography{refs}

\clearpage
\onecolumngrid
\appendix
\section*{Appendix}
\subsection{Circuits with exact solutions for OTOC$^{(2)}$}
\label{sec:benchmark}
\begin{figure*}[htb!]
\centering
\includegraphics[width=0.5\textwidth]{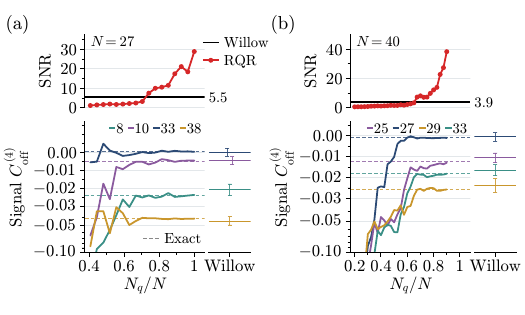}
\caption{\textbf{OTOC$^{(2)}$ on circuits with exact solutions.}
(a) and (b)~OTOC$^{(2)}$ on 27- and 40-qubit circuits, respectively.
Top, SNR from RQR (red) with respect to the exact signals of 50 circuits as a function of the fraction of worldlines in the register, $N_q/N$. The black line gives the SNR of Google's Willow processor~\cite{google2025echoes}. The smallest register whose SNR exceeds Willow's is $N_q=20$ and $27$ in (a) and (b), respectively.
Bottom, signals of the two circuits with the smallest and the two with the largest relative errors with respect to the exact values at $N_q=20$ and $27$. Dashed lines give the exact values released with Ref.~\cite{google2025echoes}. At right, solid lines show the signals measured on Willow, with one standard deviation (see Appendix~\ref{sec:benchmark}). The legend gives the circuit IDs. The signal axes are linear down to $-0.03$ and logarithmic below this value.} 
\label{fig:2}
\end{figure*}

Google released exact values of $\Coff$ for its circuits of up to 40 qubits~\cite{google2025echoes}. We use the first 50 circuits of each of the sets at $N=27$ and $40$ qubits, with $d=17$ and 22 cycles, respectively. 
The SNR of our predictions increases with increasing register size and exceeds that of the processor once the register contains $N_q/N=0.74$ and $0.68$ of the worldlines for $N=27$ and $40$, respectively (Fig.~\ref{fig:2}). 
Here, unlike for the $65$-qubit results in the main text, all circuits of a fixed size use the same register. For each circuit, we simulate eight samples with and without Pauli string insertions and estimate $\Coff$ as the difference of the two. With all worldlines in the register ($N=N_q$), the SNR is limited by the Monte Carlo noise of the insertions, which the released exact values average over 20 random samples. 
The uncertainties of the 40-qubit processor values (Fig.~\ref{fig:2}b) are those published in Ref.~\cite{google2025echoes}. 
At 27 qubits, the error bars show one standard deviation of the empirical error model of Ref.~\cite{google2025echoes}, $\sqrt{a^2+(bx)^2}$ for an exact value $x$, fitted to all 250 published pairs of processor and exact values ($a=2.2\times10^{-3}$, $b=0.103$).

\subsection{Signals of all 65-qubit OTOC$^{(2)}$ circuits}
\label{sec:apxd-signals}
\begin{figure*}[t]
\centering
\includegraphics[width=\textwidth]{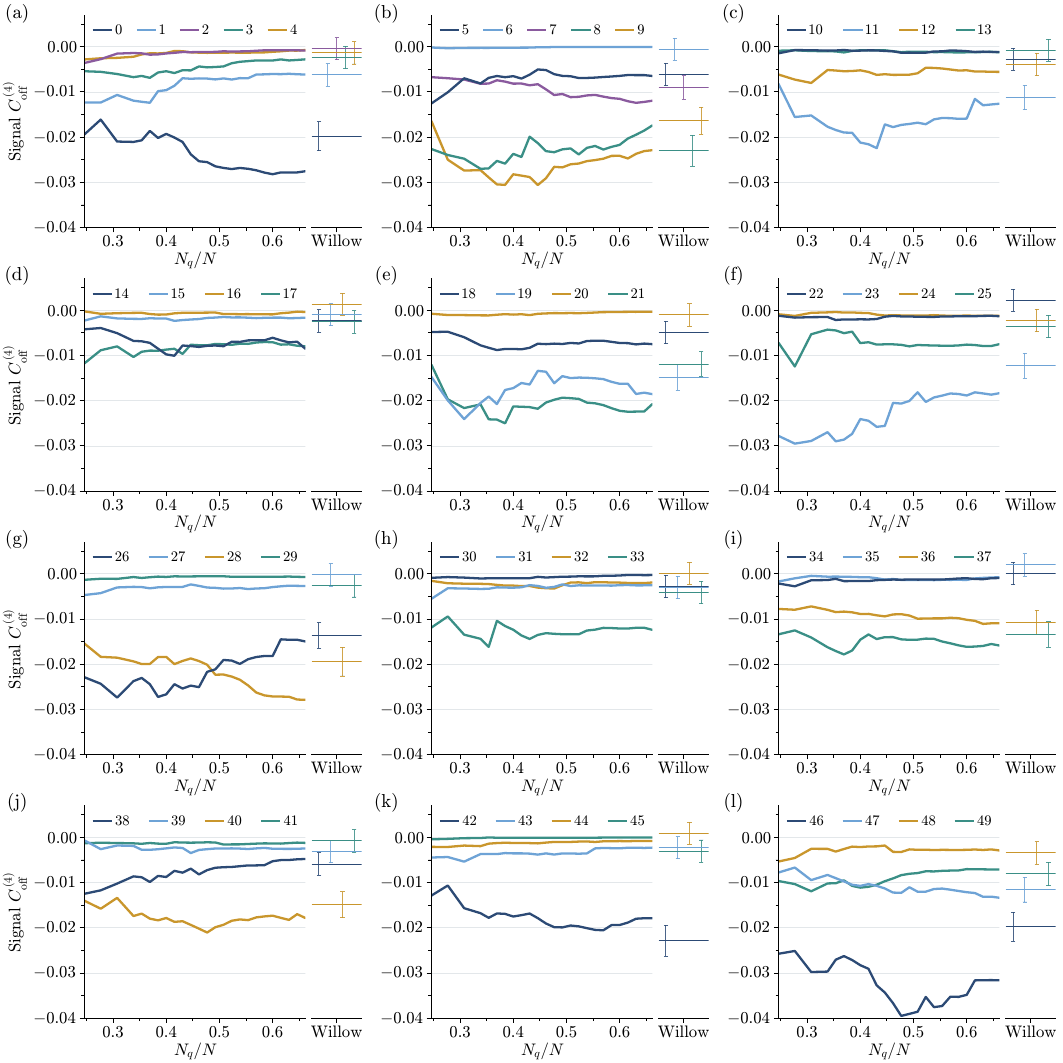}
\caption{\textbf{Signals of all 50 circuits of the 65-qubit OTOC$^{(2)}$ experiment.}
(a--l)~Predicted signals from RQR of all circuits as a function of the fraction of register worldlines $N_q/N$, for registers of 16 to 43 worldlines. The legend gives the circuit IDs. The right-hand side of each plot shows the values measured on Willow~\cite{google2025echoes}, in the color of the corresponding prediction, with their published 95\% intervals.}
\label{fig:apxd-signals}
\end{figure*}

Figure~\ref{fig:apxd-signals} shows the predicted signals for all 50 circuits, corresponding to the data presented in Fig.~\ref{fig:google}, together with the values measured on Willow. Most signals change little beyond about half of the worldlines, whereas a few signals, mostly the largest by magnitude, still change beyond $N_q/N=0.6$.

\subsection{Simulation of OTOC$^{(1)}$ circuits}
\label{sec:otoc1-method}
\subsubsection{Method}
For simulations of OTOC$^{(1)}$, we use a register which consists of the worldlines that interact with $q_m$, directly or through other worldlines, within the first cycles. For register sizes between full cycles, the worldlines of the next cycle are added one at a time, starting with those that couple most often to the register. The register is the same for all circuits of a set and, unlike in the main text, does not contain the worldlines of $B$. 

Each worldline is treated exactly up to its last full cycle before it couples to a worldline outside the register or to one that is no longer treated exactly. Outside, including later gates between register worldlines, the butterfly operator is propagated backward from the last cycle as a sampled path of product operators, similar to a stochastic form of Pauli propagation~\cite{rall2019} but neglecting the interference between different paths. 
A path starts with one operator per worldline, $X$ on those of $B$ and the identity on all others. Single-qubit gates act exactly on these operators, whereas a two-qubit gate turns the product of two operators into a sum of up to four orthogonal products (operator-Schmidt decomposition), of which one is sampled with probability equal to its squared coefficient. 
When a path reaches the register boundary, all exactly treated register gates are applied to $|0\rangle^{\otimes N_q}$, followed by the operators of the path, the register gates that affect $q_m$ are undone and $\langle Z_{q_m}\rangle$ is evaluated. Operators outside the register are unitary and do not contribute. 

The signal $C^{(2)}$ is then calculated as the mean over sampled paths. It retains all interference among the exactly treated gates and becomes exact for $N_q=N$. 
We use a variable number of samples -- from $2\times10^8$ to $3\times10^3$ per circuit -- depending on register size, such that the sampling error is small.

For the OTOC$^{(1)}$ simulation, the circuits released with Ref.~\cite{google2025echoes} comprise 50 circuits at $N=40$ with $d=27$ and exact values, and 50 circuits at $N=95$ with $d=29$, four butterfly qubits and processor values only, which we compare below to our simulations.

\subsubsection{40 qubits}
Against the exact values released with Ref.~\cite{google2025echoes} (Fig.~\ref{fig:otoc1-row}a), a register of 12 worldlines ($N_q/N=0.3$) reaches the SNR of the processor of 5.4, and the individual signals converge to their exact values with increasing register size. The exact values released with Ref.~\cite{google2025echoes} were computed with a state-vector simulation of all 40 qubits.

We also compare our results with the cached Monte Carlo (CMC) method of Ref.~\cite{google2025echoes}, which is approximate. It reaches an SNR of 5.3 and requires six days per circuit on a single H100~\cite{google2025echoes}, compared with about 20 minutes on one CPU core for our register of 12 worldlines.

\subsubsection{95 qubits}
For the larger circuits, no exact values are available, and we compare our results with the tensor-network Monte Carlo (TNMC) estimates of Ref.~\cite{google2025echoes}, which are approximate because TNMC contracts the circuit exactly only between three time cuts (cycles 10, 16 and 22), at which it samples Pauli strings. The comparison is in standardized units (zero mean and unit standard deviation over the 50 circuits), the form in which the TNMC estimates are published.

\begin{figure*}[t]
\centering
\includegraphics[width=\textwidth]{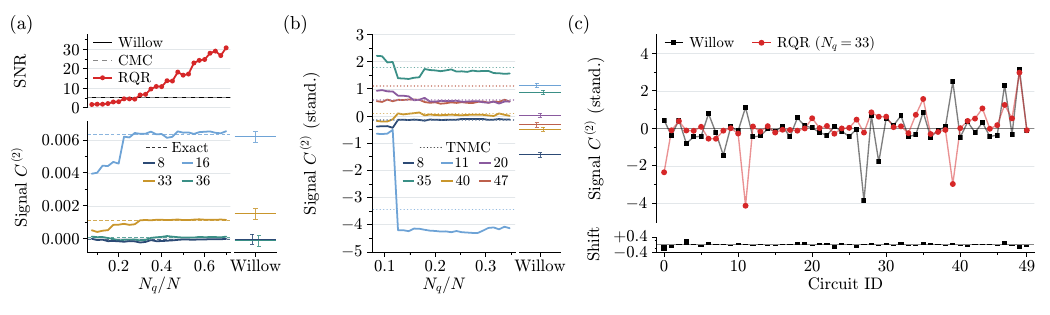}
\caption{\textbf{OTOC$^{(1)}$ simulations at 40 and 95 qubits.}
(a)~40 qubits. Top, SNR of the RQR predictions (described in Appendix~\ref{sec:otoc1-method} for OTOC$^{(1)}$) with respect to the exact values. 
Solid black and dashed gray lines give the SNR of Willow and of Google's cached Monte Carlo (CMC)~\cite{google2025echoes}, respectively. Bottom, signal $C^{(2)}$ versus $N_q/N$ of the two circuits with the smallest and the two with the largest relative error compared to the exact values (dashed lines) at 12 worldlines. Right side: Willow's measurements with errors from the empirical error model of Ref.~\cite{google2025echoes}.
(b)~95 qubits. Signals of the three circuits closest to and farthest from Google's tensor-network Monte Carlo (TNMC, dotted lines) estimates~\cite{google2025echoes} at 15 worldlines.
(c)~All 50 circuits at 95 qubits. Top: Willow's measurements (black) and predictions of $C^{(2)}$ with 33 worldlines (red) versus circuit ID. Bottom, change of each prediction (shift) from 15 to 33 worldlines. Signals in (b) and (c) are in standardized units (stand.).}
\label{fig:otoc1-row}
\end{figure*}

Our predictions agree with the TNMC estimates from a register of 12 worldlines onwards (Fig.~\ref{fig:otoc1-row}b) and change only slightly when the register grows from 15 to 33 worldlines (Fig.~\ref{fig:otoc1-row}c, bottom). With the largest registers (33 worldlines at 95 qubits), the first 8 of 29 cycles are treated exactly.

With a register of 15 worldlines, a circuit requires about one minute on a laptop computer (74~s with $2\times10^4$ samples), compared with about half an hour on the processor and an estimated three days for an exact contraction on the Frontier supercomputer~\cite{google2025echoes}. 
However, neither our predictions nor the TNMC estimates~\cite{google2025echoes} correlate with the values measured on the processor at 95 qubits (Fig.~\ref{fig:otoc1-row}c).

\subsection{Geometry-based register selection}
\label{sec:geom-register}
The 50 circuits of Google's 65-qubit OTOC$^{(2)}$ experiment share the same two-qubit gate layout and locations of $M$ and $B$, differing only in their random single-qubit rotations. Here we separate the roles of circuit geometry and gate-specific structure by comparing the circuit-specific registers of the Methods against a single, circuit-independent register determined solely from the circuit geometry.

\begin{figure*}[t]
\centering
\includegraphics[width=0.98\textwidth]{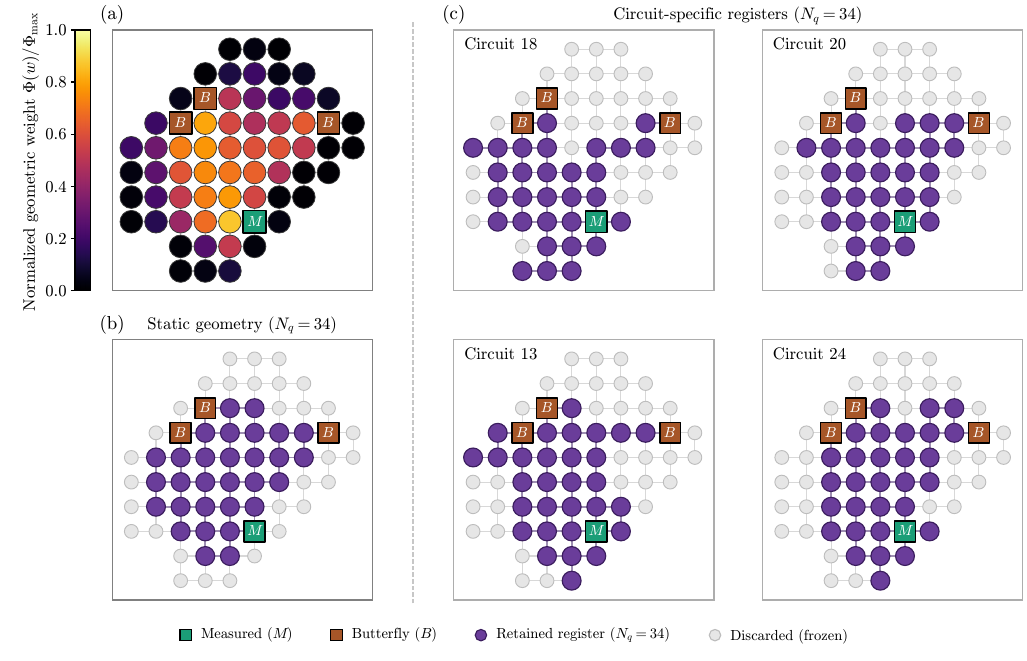}
\caption{\textbf{Geometry-based and circuit-specific register selection on the 65-qubit Willow lattice.}
Each worldline is plotted at its $t=0$ physical qubit position.
(a)~Normalized geometric weight $\Phi(w)/\Phi_{\max}$, as defined in Eq.~\eqref{eq:causal-flow}, for each worldline outside $M$ and $B$.
(b)~Static geometry-based register of $N_q=34$ worldlines obtained by retaining $M$, $B$ and the sites with the largest geometric weight.
(c)~Circuit-specific registers of the same size selected via the Pauli walk of the Methods for four representative circuits (IDs 18, 20, 13 and 24).}
\label{fig:willow-geom-regs}
\end{figure*}

To construct a gate-agnostic register, we replace the specific single-qubit rotations with uniform local mixing, assuming each rotation maps any non-identity Pauli operator to $X$, $Y$ or $Z$ with equal probability. Propagating operator occupancy deterministically forward from $M$ and backward from $B$ along the two-qubit gate graph in a mean-field approximation of the Pauli walk yields occupancy probabilities $p_{\mathrm{fwd}}(w,t)$ and $p_{\mathrm{bwd}}(w,t)$ for each worldline $w$ at cycle $t$. We then assign each worldline a geometric weight
\begin{equation}
\Phi(w) = \sum_{t=0}^{T-1}\sin^2(\phi_{w,t}/2)\,p_{\mathrm{fwd}}(w,t)\,p_{\mathrm{bwd}}(w,t+1),
\label{eq:causal-flow}
\end{equation}
where $T$ is the circuit depth and $\phi_{w,t}$ is the coupling phase of the two-qubit gate acting on worldline $w$ at cycle $t$ (zero if none acts). Physically, $\Phi(w)$ measures the cumulative entangling interaction on worldline $w$ within the spacetime overlap of the forward lightcone from $M$ and the backward lightcone from $B$. Retaining the worldlines of $M$ and $B$ together with those of largest $\Phi(w)$ defines a single static, geometry-based register of size $N_q$; see Fig.~\ref{fig:willow-geom-regs}(a,b).

\subsubsection{Comparison with circuit-specific registers}
As shown in Fig.~\ref{fig:willow-geom-regs}(a), the normalized geometric weight $\Phi(w)/\Phi_{\max}$ is concentrated along a central corridor connecting $M$ and $B$ and falls off rapidly toward the periphery. Comparing the resulting static geometry-based register against the circuit-specific registers of four representative circuits at $N_q=34$ shown in Fig.~\ref{fig:willow-geom-regs}(b,c) reveals a clear three-way partition across the full 50-circuit ensemble: 23 worldlines are retained in every circuit, 21 are always omitted, and the specific single-qubit rotations determine which 11 of the remaining 21 boundary worldlines enter each register. This suggests classifying the worldlines into three regimes: (i)~\emph{principal} worldlines, which are essential from geometry alone, (ii)~\emph{conditional} worldlines along the boundary of the causal corridor, whose importance depends on the specific single-qubit gates in a given circuit and (iii)~\emph{negligible} worldlines on the periphery, which contribute little from geometry alone.

\begin{figure*}[t]
\centering
\includegraphics[width=0.44\textwidth]{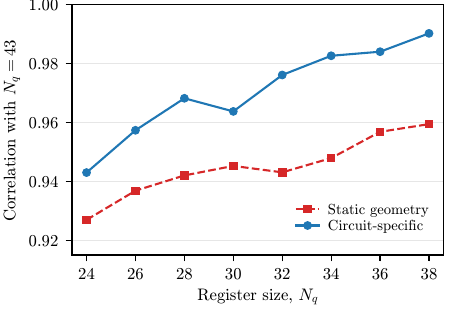}
\caption{\textbf{Geometry-based versus circuit-specific registers for Google's 65-qubit OTOC$^{(2)}$ experiment.}
Pearson correlation $\rho$ across all 50 circuits between the RQR predictions of $C^{(4)}_{\mathrm{off}}$ at register size $N_q$ ($N_q=24$--$38$) and the $N_q=43$ reference predictions, comparing the static geometry-based register (red squares) against circuit-specific registers (blue circles) which we use for our results in the main text.}
\label{fig:geom-ablation}
\end{figure*}

This picture is reinforced by Fig.~\ref{fig:geom-ablation}, which compares the Pearson correlation of both register choices against the $N_q=43$ RQR predictions across all 50 circuits, taken here as a de facto ground truth. At small register size ($N_q=24$), the difference in accuracy between the static geometry-based and circuit-specific registers is mild, suggesting that both approaches favor a common set of principal worldlines. As the register grows into the regime of \emph{conditional} worldlines ($N_q > 24$), however, the two curves separate more widely: the static register improves slowly to $\rho\approx 0.96$ at $N_q=38$, whereas circuit-specific selection climbs steadily to $\rho\approx 0.99$.

\subsection{Geometric weights across circuit variants and larger devices}
\label{sec:geom-landscapes}
\begin{figure*}[t]
\centering
\includegraphics[width=0.98\textwidth]{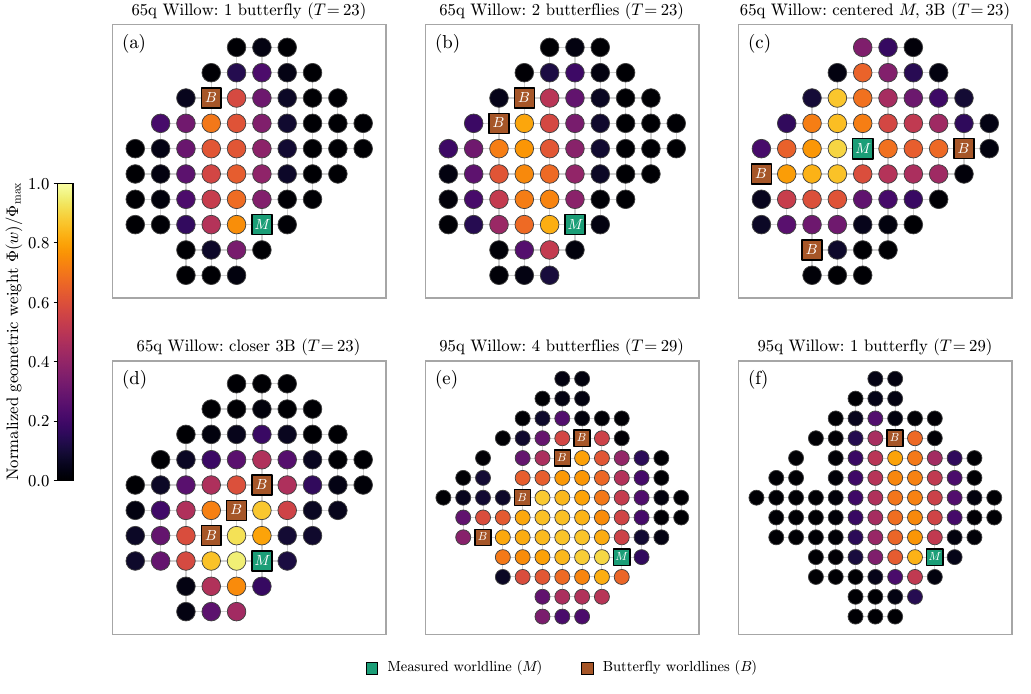}
\caption{\textbf{Normalized geometric weights on the 65- and 95-qubit Willow lattices.}
Each circle shows $\Phi(w)/\Phi_{\max}$ from Eq.~\eqref{eq:causal-flow} for a worldline outside $M$ and $B$, plotted at its $t=0$ physical qubit position; in each panel, $\Phi_{\max}$ is the largest weight over all worldlines, including $M$ and $B$.
(a,b)~65-qubit Willow circuit ($T=23$) retaining one or two of the original three butterflies.
(c)~65-qubit circuit ($T=23$) with $M$ moved to the center of the lattice and three spread butterflies.
(d)~65-qubit circuit ($T=23$) with the three butterflies moved closer to the original position of $M$.
(e,f)~95-qubit Willow circuit ($T=29$) with all four butterflies or a single butterfly, respectively.}
\label{fig:dgeom-variants}
\end{figure*}

Accurately predicting the register size $N_q$ required for RQR simulations of larger OTOC experiments remains ongoing work. Nevertheless, because the normalized geometric weight $\Phi(w)/\Phi_{\max}$ of Eq.~\eqref{eq:causal-flow} depends only on the two-qubit gate layout, circuit depth $T$ and locations of $M$ and $B$, it provides an inexpensive, simulation-free indicator of which worldlines contribute most strongly to the echo signal. Figure~\ref{fig:dgeom-variants} maps $\Phi(w)/\Phi_{\max}$ across four variants of the 65-qubit Willow architecture and two configurations of Google's 95-qubit Willow lattice.

Comparing the one-, two- and three-butterfly configurations on the 65-qubit Willow lattice in Figs.~\ref{fig:dgeom-variants}(a,b) and~\ref{fig:willow-geom-regs}(a) shows that each additional butterfly opens another backward causal cone, broadening the high-weight corridor and adding roughly 4--6 worldlines to the required register per butterfly. At fixed chip size and depth, operator placement also strongly governs the extent of the causal diamond: moving $M$ to the center of the 65-qubit lattice surrounded by spread butterflies illuminates much of the interior bulk, as seen in Fig.~\ref{fig:dgeom-variants}(c), while bringing the three butterflies closer to the original $M$, as in Fig.~\ref{fig:dgeom-variants}(d), similarly concentrates weight across the lower-central bulk. On the larger 95-qubit Willow lattice at depth $T=29$, retaining all four butterflies fills over half of the device with high-weight worldlines, as shown in Fig.~\ref{fig:dgeom-variants}(e), which could exceed current state-vector register capacities. In contrast, Fig.~\ref{fig:dgeom-variants}(f) shows that keeping a single butterfly contracts the active region into a much narrower diagonal corridor.

\clearpage
\end{document}